# Finite-time bounds on nonadiabatic transitions and stability of geometric resonance in driven two-level systems

Shiqi Zhou[*]

* Author to whom correspondence should be addressed. Electronic mail: chixiayzsq@163.com

School of Physics, Central South University, Changsha, Hunan, P. R. China

**Abstract:** We establish finite-time bounds, saturation criteria, and quantitative stability estimates for transitions between instantaneous eigenstates of driven two-level Hamiltonians, while separating results that are geometric consequences from results that provide a new pathwise classification. A projector argument gives an upper bound determined by the length of the path traced by the instantaneous eigenspace. For a constant-magnitude rotating field, we obtain the exact probability and identify the geometric-resonance condition under which the path-length bound is attained. We prove strict nonsaturation away from resonance, derive a nonasymptotic quartic-in-time error bound, and calculate the sharp coefficient of the quadratic geometric-detuning law for a fixed observation interval. We then extend the analysis to regular, nonuniform paths on the Bloch sphere. In a frame constructed from the tangent and normal vectors of the path, exact saturation is equivalent to cancellation of the energy splitting by the signed geodesic rotation rate. For arbitrary time-dependent residual detuning we prove quadratic stability with the sharp uniform constant $1/4$ in its integrated absolute magnitude. The second-order response functional is converted into a positive quadratic form, whose strict and degenerate regimes and complete endpoint null space are classified explicitly. Direct numerical integration of the Schrödinger equation for circular and shaped trajectories confirms these results. Amplitude- and slew-limited corollaries translate the integrated bound into hardware-level waveform specifications. A rotating-frame NV-center mapping and a bound-selection benchmark connect the theory to measurable calibration data. The theory gives analytic design rules for coherent population transfer, detuning calibration, and control-error assessment in effective two-level systems.

## I. Introduction

A time-dependent two-level Hamiltonian is a fundamental model of driven spins, coherently controlled atomic transitions, and qubits. Its instantaneous eigenspaces generally evolve along paths on the Bloch sphere while the state evolves according to the Schrödinger equation. The competition between the motion of the eigenspaces and the dynamical rotation determines the transition probability. Quantitative statements at finite time are particularly useful when the duration of an operation is prescribed and the asymptotic limit of an arbitrarily slow protocol is unavailable.

The adiabatic theorem [1], geometric phases [2], geometric corrections to adiabatic conditions [3,4], and bounds on nonadiabatic transitions [5,6,7] provide complementary perspectives on this problem. In particular, the quantum geometric potential is known to equal the geodesic curvature of a two-level adiabatic orbit [3], and recent work on geometric diabatic control has used this curvature to close an effective gap and enhance tunnelling [20,21,22]. Rigorous gap-dependent estimates for the adiabatic approximation [8] and transitionless driving protocols [9,10] provide useful control benchmarks. The geometric approach reveals a direct constraint on how rapidly the overlap with an instantaneous eigenspace can change. This viewpoint is connected to the quantum geometric tensor [11,12,13] and to geometric formulations of quantum speed limits [14,15]. A geometric bound raises two further questions. When can the bound actually be attained for an entire finite-time interval, and how sensitively does its attainment depend on a residual control error? The present work addresses these questions at the level of exact pathwise conditions and uniform finite-time estimates. These questions connect the geometry of the path with the dynamical phase accumulated by the state. Recent platform studies have made this connection experimentally relevant. Off-resonance errors have been identified as a limiting control imperfection for silicon spin-qubit geometric gates [25]. Nonadiabatic geometric gates have also been proposed for Andreev spin qubits and tunable superconducting circuits [26,27]. Experiments with diamond NV centers demonstrate that geometric control can improve robustness against several simultaneous control errors [28]. Related two-level interference mechanisms have been used for nonadiabatic topological transport [29], while geometric optimization has recently been applied to error-resilient Rydberg-atom gates [30]. These results motivate a finite-time population criterion that can be evaluated directly from calibrated drive parameters and instantaneous-basis measurements.

We address both questions by comparing an exact transition probability to a path-length estimate. For a field rotating on a latitude at constant speed, the comparison reduces to a perfect-square identity. The identity defines a scalar geometric detuning, gives an exact saturation criterion, and implies a quadratic loss of saturation. Beyond the exact closed-form model, the underlying mechanism can be expressed in a frame tied to a regular Bloch-sphere path, where the longitudinal component of the effective Hamiltonian becomes the difference between the energy splitting and the rate at which the tangent turns in the local tangent plane.

The principal results are organized around one unified $SU(2)$ moving-frame construction. First, a projector argument provides the geometric path-length envelope. Second, **Theorem 1** gives a sharp, nonperturbative stability bound for every continuous time-dependent residual detuning and proves the universal coefficient $1/4$ optimal. **Theorem 2** classifies equality with the geometric envelope for arbitrary regular Bloch-sphere paths. **Theorem 3** derives the full second-order response functional. After reparametrizing by the accumulated path length, the functional is shown to be strictly positive definite before the antipodal point and positive semidefinite at the antipodal point. Its null space is completely characterized by one weighted cancellation condition at the endpoint. This gives a precise mathematical statement of when transient detuning errors can cancel in endpoint population while still producing a first-order transverse coherence.

The geometric quantities used here have established antecedents in the quantum geometric potential, geodesic curvature, and geometric amplitude-factor literature [3,4], [20,21,22]. The gauge-invariant quantum-geometric-potential formulation and its inter-level extension are also relevant to the path variable used below [33]. The contribution of the present formulation is the finite-time $SU(2)$ classification and the function-space analysis of the second-order response. The exact rotating-field solution is retained as a calibration model, while the regular-path theorems apply to shaped trajectories whose Hamiltonians at different times need not commute. The resulting statements are tested by direct Schrödinger-equation integration, and their NV-center example is expressed in quantities accessible through phase-programmed microwave control and instantaneous-basis population readout.

The paper is arranged as follows. Section II introduces the path frame, derives the effective $SU(2)$ Hamiltonian, and proves Theorem 1. Section III proves Theorem 2 and Theorem 3, then specializes them to circular motion and derives the finite-time detuning coefficient. Section IV reports the numerical tests, physical design rules, and NV-center calibration example. The appendices give the exact rotating-frame solution and the dimensionless reproduction formulas.

The geometric quantities in this paper have established antecedents. The quantum geometric potential and its relation to geodesic curvature were introduced as corrections to adiabatic conditions [3]. The curvature interpretation for two-level Hamiltonians was developed geometrically in [4], and the gauge-invariant inter-level extension was discussed in [33]. Detuning-only shortcuts and resonance conditions for a fixed transverse drive were studied in [32]. These results provide the geometric and solvable benchmarks used here.

The present manuscript makes more specific claims. Their logical status relative to the cited results is summarized in the following paragraph.

The relation to previous work can be summarized as follows. The signed curvature or quantum geometric potential is taken from established geometric corrections and gauge-invariant formulations [3,4,33] and enters the local longitudinal term $d = B - \kappa$ in a fixed $SU(2)$ frame. The exact circular rotating-field solution and detuning-control benchmarks [16,32] provide the finite-time detuning coefficient and calibration tests. Projector and quantum-speed-limit bounds [6,7] supply the path-length population envelope used for interval-wide equality. Local effective-gap cancellation motivates the general-path condition $B(t) = \kappa(t)$ , while Theorem 2 proves its finite-interval necessity and sufficiency. Existing robust-control estimates use different perturbative or spectral quantities [23,24] whereas Theorem 1 proves $D_T \leq M(T)^2/4$ and the optimal universal constant. Second-order response formulas are known in several control settings [11,23,24] while Theorem 3 proves strict positivity for $0 < R < \pi$ , endpoint semidefiniteness, the complete null space, and $O(\epsilon^4)$ endpoint cancellation.

The novelty claim is therefore attached to the finite-time equality, optimal integrated stability, and function-space response classification, not to the geometric potential itself. The numerical tests are designed to check each of these three statements separately.

## II. Unified $SU(2)$ framework

### A. Regular Bloch-sphere paths and the moving frame

Consider a driven two-level Hamiltonian, after removal of an irrelevant multiple of the identity,

$$H(t) = \frac{\hbar B(t)}{2}\,\mathbf{n}(t) \cdot \boldsymbol{\sigma}, \qquad B(t) > 0, \qquad \mathbf{n}(t) \in S^2. \quad (1)$$

Assume $\mathbf{n} \in C^2([0,T],S^2)$ and that its speed $v(t) = |\dot{\mathbf{n}}(t)|$ is strictly positive. Define the positively oriented moving frame

$$\mathbf{e}_1 = \frac{\dot{\mathbf{n}}}{v}, \qquad \mathbf{e}_2 = \mathbf{n} \times \mathbf{e}_1, \qquad \mathbf{e}_3 = \mathbf{n}. \quad (2)$$

The signed rotation rate of the tangent inside the tangent plane is

$$\kappa(t) = \mathbf{e}_2 \cdot \dot{\mathbf{e}}_1 = \frac{\mathbf{n}\cdot(\dot{\mathbf{n}}\times\ddot{\mathbf{n}})}{|\dot{\mathbf{n}}|^2}. \quad (3)$$

It equals the signed geodesic curvature multiplied by the path speed. Choose a continuous spinor lift $S(t) \in SU(2)$ such that $S\sigma_j S^\dagger = \mathbf{e}_j \cdot \boldsymbol{\sigma}$. Writing $|\psi(t)\rangle = S(t)|\chi(t)\rangle$ gives the exact effective equation

$$i\frac{d}{dt}|\chi\rangle = H_f(t)|\chi\rangle, \qquad H_f(t) = \frac{1}{2}\left[-v(t)\sigma_y + d(t)\sigma_z\right], \qquad d(t) = B(t) - \kappa(t). \quad (4)$$

Indeed, orthonormality gives $\dot{\mathbf{e}}_1 = \kappa\mathbf{e}_2 - v\mathbf{n}$, $\dot{\mathbf{e}}_2 = -\kappa\mathbf{e}_1$, and $\dot{\mathbf{n}} = v\mathbf{e}_1$. The spinor angular velocity is therefore $\boldsymbol{\varpi} = v\mathbf{e}_2 + \kappa\mathbf{n}$. The transformed Hamiltonian is $B\sigma_z/2 - \left(v\sigma_y + \kappa\sigma_z\right)/2$, which proves Eq. (4). The scalar $d = B - \kappa$ is the residual longitudinal field in the path frame. It is the corrected gap in this gauge. Its relation to quantum-geometric-potential formulations is discussed in Sec. IV.

Let

$$A(t) = \int_0^t v(s)\,ds, \qquad M(t) = \int_0^t |d(s)|\,ds. \quad (5)$$

For the initial positive instantaneous eigenstate, let $p_d(t)$ be the negative instantaneous-basis population. If $d = 0$, all effective Hamiltonians in Eq. (4) are proportional to $\sigma_y$ and

$$p_0(t) = \sin^2\left[\frac{A(t)}{2}\right]. \quad (6)$$

The Bloch vector $(x, y, z) = \langle\chi|\boldsymbol{\sigma}|\chi\rangle$ obeys

$$\dot{x} = -vz - dy, \qquad \dot{y} = dx, \qquad \dot{z} = vx, \qquad \left(x(0), y(0), z(0)\right) = (0,0,1), \quad (7)$$

and $p_d = (1 - z)/2$.

For comparison, a direct projector argument gives the geometric path bound. If $P(t) = [I + \mathbf{n}(t) \cdot \boldsymbol{\sigma}]/2$ and $F(t) = \langle\psi(t)|P(t)|\psi(t)\rangle$, then $|\dot{F}| \leq 2 \parallel \dot{P} \parallel \sqrt{F(1 - F)}$ and $\parallel \dot{P} \parallel = v/2$. Hence, whenever $A(t) \leq \pi$,

$$p_d(t) \leq p_0(t) = \sin^2[A(t)/2]. \quad (8)$$

To see the angle estimate explicitly, write $g(t) = \arccos\sqrt{F(t)}$. On intervals with the overlap strictly between zero and one, the differential inequality above implies $|\dot{g}| \leq v/2$. Integrate this inequality for the angle clipped away from its endpoints and then remove the clipping. Continuity gives $|g(t) - g(s)| \leq [A(t) - A(s)]/2$ for all times in the interval. Since the initial angle is zero, Eq. (8) follows.

This path-length envelope is a geometric baseline. The following theorem controls the deviation from the resonant trajectory even when $A(t)$ is larger than $\pi$.

## B. Theorem 1: sharp uniform stability bound

**Theorem 1 (Sharp uniform stability bound).** Let $v > 0$ and $d$ be continuous on $[0, T]$, and let $p_d$ and $p_0$ be generated by Eqs. (4)–(7) from the same initial state. Then

$$D_T \equiv \max_{0 \le t \le T} |p_d(t) - p_0(t)| \le \frac{1}{4} M(T)^2. \quad (9)$$

The coefficient $1/4$ is optimal over the class of continuous residual detunings. Thus no smaller constant gives a uniform bound in terms of $M(T)$ alone.

**Proof.** The resonant solution is $x_0 = -\sin A$, $y_0 = 0$, and $z_0 = \cos A$. From the second equation in Eq. (7),

$$|y(t)| \le \int_0^t |d(s)| \, ds = M(t). \quad (10)$$

The difference $(x - x_0, z - z_0)$ satisfies a forced planar rotation system. Its rotation kernel has unit norm, so variation of constants and the third equation in Eq. (7) give

$$|z(t) - z_0(t)| \le \int_0^t |d(s)y(s)| \, ds \le \int_0^t |d(s)| M(s) \, ds = \frac{1}{2} M(t)^2. \quad (11)$$

Since $p = (1 - z)/2$, Eq. (9) follows because $M(t)$ is nondecreasing.

To prove optimality, take $T = \pi$, $v = 1$, and let $d_{\lambda,\rho}(t) = \lambda h_\rho(t)$, where $h_\rho$ is a positive normalized Gaussian centered at $t_0 = \pi/2$ on $[0, \pi]$ with $\rho > 0$ and $h_\rho(t) \propto \exp\left[-\left((t - t_0)/\rho\right)^2\right]$. For positive amplitudes, $M(T) = \lambda$. At the endpoint, the unperturbed state has zero positive-state amplitude. First-order perturbation theory in the interaction picture gives the positive-state amplitude $-\frac{i\lambda}{2} \int_0^\pi h_\rho(s) \sin s \, ds + O(\lambda^2)$. The endpoint deficit is the squared modulus of this amplitude, and the maximum deviation is at least that deficit. Hence, as the positive amplitude tends to zero, the lower limit of $D_T/\lambda^2$ is at least $Q_{h_\rho}(\pi)$, where

$$Q_{h_\rho}(\pi) = \frac{1}{4} \left[ \int_0^\pi h_\rho(s) \sin s \, ds \right]^2. \quad (12)$$

As $\rho \to 0^+$, the bracket tends to one. Taking the positive detuning amplitude to zero first, and then the Gaussian width to zero, the supremum of $D_T/M(T)^2$ is at least $1/4$. Together with Eq. (9), this proves the optimal coefficient. The construction is physically admissible because a latitude with $v = \kappa = 1$ and $B(t) = 1 + d_{\lambda,\rho}(t)$ has a positive gap for sufficiently small $\lambda$. This proves sharpness as a supremum over continuous profiles.

The theorem has two useful hardware corollaries, $D_T \leq d_{\max}^2 T^2/4$ when $|d| \leq d_{\max}$, and $D_T \leq L_d^2 T^4/16$ when $d(0) = 0$ and $|\dot{d}| \leq L_d$. The first is amplitude limited and the second is slew limited.

### C. Circular specialization

For a field rotating at constant polar angle with positive transverse amplitude and positive angular velocity,

$$H(t) = \frac{\hbar}{2}\left[\Omega\cos(\omega t)\sigma_x + \Omega\sin(\omega t)\sigma_y + \Delta\sigma_z\right], \quad (13)$$

$$B = (\Omega^2 + \Delta^2)^{1/2}, \qquad \sin\theta = \Omega/B, \qquad \cos\theta = \Delta/B, \quad (14)$$

$$v = a = \omega\sin\theta = \frac{\omega\Omega}{B}, \qquad \kappa = \omega\cos\theta, \qquad d = B - \kappa = \frac{\delta_g}{B}, \quad (15)$$

where $\delta_g = B^2 - \Delta\omega$. In the laboratory rotating frame, $K = [\Omega\sigma_x + (\Delta - \omega)\sigma_z]/2$ and $\Lambda = [\Omega^2 + (\Delta - \omega)^2]^{1/2}$ satisfy

$$\Lambda^2 = a^2 + d^2. \quad (16)$$

The exact transition probability is

$$p_d(t) = \frac{a^2}{\Lambda^2}\sin^2(\Lambda t/2). \quad (17)$$

This solvable limit is closely related to detuning-only shortcuts to adiabaticity, where constant transverse drive and shaped detuning are used to engineer resonant transfer [32]. Here the exact solution serves as a benchmark for the general pathwise stability and response theorems.

At $d = 0$, Eq. (17) reduces to Eq. (6), which is the circular instance of the saturation condition in Theorem 2.

## III. Main results

### A. Theorem 2: geometric saturation classification

**Theorem 2 (Geometric saturation classification).** Under the regularity assumptions of Sec. II A, let $A(T) \leq \pi$. Then

$$p_d(t) = \sin^2[A(t)/2] \quad \text{for every} 0 \leq t \leq T \quad (18a)$$

if and only if

$$d(t) = B(t) - \kappa(t) = 0 \quad \text{for every} t \in [0, T]. \quad (18b)$$

**Proof.** If $d = 0$, the effective Hamiltonian in Eq. (4) commutes at different times and its propagator is $U_0(t) = \exp\left[i\sigma_y A(t)/2\right]$, which gives Eq. (6).

Conversely, suppose equality holds. Then $z(t) = \cos A(t)$ and Eq. (7) gives $x(t) = -\sin A(t)$. Since the Bloch vector has unit length, $y(t) = 0$ throughout the interval because $A(t) \in [0, \pi]$. Thus $0 = \dot{y} = d(t)x(t) = -d(t)\sin A(t)$. On the open interval $0 < A(t) < \pi$, this implies $d(t) = 0$. Continuity extends the result to both endpoints. The condition is also sufficient by the first part.

The theorem is a pathwise statement. It does not require constant speed, constant $B$, commuting laboratory-frame Hamiltonians, or a latitude. It uses the signed curvature through $\kappa$, so reversing the orientation of a path changes the resonance condition. A path with $\kappa \leq 0$ on an interval cannot saturate with a strictly positive $B$ under the adopted orientation.

The angle argument also establishes strictness at any individual observation time in the geometric interval. If $g(t) = A(t)/2$ at a time with $0 < A(t) \leq \pi$, the angle Lipschitz estimate implies $g(s) \geq A(s)/2$ for every $0 \leq s \leq t$. Equation (8) supplies the reverse inequality. Hence equality at that time requires equality throughout the preceding interval, and Theorem 2 forces the residual detuning to vanish there. In particular, a nonzero constant residual detuning cannot attain the envelope at positive times in this interval.

## B. Theorem 3: second-order response, positivity, and null space

Let $d(t) = \epsilon h(t)$ with $h$ continuous. Reparametrize by $r = A(s)$ and write $R = A(t)$, $s = s(r)$, and $\eta(r) = h\big(s(r)\big)/v\big(s(r)\big)$. Define

$$J(r) = \int_0^r \eta(u) \sin u \, du. \quad (19)$$

Because the equations are invariant under $(\epsilon, y) \mapsto (-\epsilon, -y)$, the population is an even analytic function of $\epsilon$ on every finite interval. The second-order response at fixed $R$ is

$$p_0(t) - p_{\epsilon h}(t) = \epsilon^2 Q_\eta(R) + O(\epsilon^4), \quad (20)$$

$$Q_\eta(R) = \frac{1}{2} \int_0^R \eta(r) J(r) \sin(R - r) \, dr. \quad (21a)$$

**Theorem 3 (Second-order response structure).** For $0 < R < \pi$,

$$Q_\eta(R) = \frac{\sin R}{4} \int_0^R \left[ \frac{J(r)}{\sin r} \right]^2 dr. \quad (21b)$$

At the antipodal endpoint $R = \pi$,

$$Q_\eta(\pi) = \frac{1}{4} J(\pi)^2 = \frac{1}{4} \left[ \int_0^\pi \eta(r) \sin r \, dr \right]^2. \quad (21c)$$

Consequently, $Q_\eta$ is strictly positive definite on continuous profiles restricted to the observation interval for $0 < R < \pi$, except for the zero profile. At $R = \pi$ it is positive semidefinite and its complete null space is

$$\mathcal{N}_\pi = \left\{\eta \in C[0,\pi]: \int_0^\pi \eta(r)\sin r\, dr = 0\right\}. \text{(21d)}$$

If $\eta \in \mathcal{N}_\pi$, the endpoint population error is $O(\epsilon^4)$ rather than $O(\epsilon^2)$. The first-order transverse component nevertheless equals $y_1(R) = -J(R)$, so a profile in the null space can leave a measurable first-order phase-sensitive coherence at intermediate times while its endpoint population has no second-order deficit. In particular, $y_1(\pi) = -J(\pi) = 0$ for an endpoint-null profile; the first-order coherence signal is transient, not an endpoint residual.

**Proof.** Expanding Eq. (7) gives $y = \epsilon y_1 + O(\epsilon^3)$ with $y_1(r) = -J(r)$, while $x$ and $z$ have only even powers. At second order the planar correction obeys $\dot{x}_2 = -vz_2 + hJ$ and $\dot{z}_2 = vx_2$, which gives Eq. (21a) by variation of constants.

For $0 < R < \pi$, use $J'(r) = \eta(r)\sin r$ and set $w(r) = \sin(R - r)/\sin r$. Then

$$2Q_\eta(R) = \int_0^R J'(r)J(r)w(r)\, dr = -\frac{1}{2}\int_0^R J(r)^2 w'(r)\, dr, \text{(21e)}$$

where the boundary term vanishes because $J(r) = O(r^2)$ and $w(r) = O(r^{-1})$ as $r \to 0^+$, while $w(R) = 0$. A direct differentiation yields $w'(r) = -\sin R/\sin^2 r$, which proves Eq. (21b). At $R = \pi$, $w(r) = 1$ and the boundary term at $r = R$ survives, giving $2Q_\eta(\pi) = J(\pi)^2/2$, which is Eq. (21c). The positivity and the null-space statements follow immediately. Evenness in $\epsilon$ removes odd orders, so $Q_\eta(\pi) = 0$ implies an $O(\epsilon^4)$ endpoint remainder. The identity for $y_1$ gives the final coherence statement.

**Lemma 1 (Uniform fourth-order remainder).** Let $H = \|\eta\|_\infty$ and $0 \le R \le \pi$. For $|\epsilon| \le 1$ the expansion in Eq. (20) is uniform and obeys

$$\left|p_0 - p_{\epsilon h} - \epsilon^2 Q_\eta\right| \le \frac{e^{RH}(RH)^4}{24}\, \epsilon^4. \text{(21f)}$$

Here the bound is deliberately conservative. It follows by moving to the interaction picture of the resonant generator and bounding the Dyson series remainder after the quadratic term. The perturbation generator has operator norm at most $|\epsilon|H$, and the population functional has norm at most one. This estimate makes the endpoint $O(\epsilon^4)$ claim uniform on bounded subsets of $C[0,\pi]$. Because all odd orders of the population vanish, the omitted terms start at fourth order. Their absolute sum is bounded by $\sum_{n=4}^{\infty} (|\epsilon|RH)^n/n! \le e^{RH}(RH)^4\epsilon^4/24$, which establishes Eq. (21f).

The strict-definiteness result is stronger than a formal second-order integral. It distinguishes two function spaces selected by the endpoint. Before the antipodal point every residual profile nonzero on the observation interval produces a strict second-order population loss. At the antipodal point the only leading-order cancellation mechanism is orthogonality to the weight $\sin r$. This is the precise transient-error cancellation rule.

## C. Circular finite-time laws

For the circular solution, define $D_T = \max_{0 \le t \le T} |p_d(t) - p_0(t)|$. From Eqs. (6), (16), and (17), two complementary nonasymptotic estimates are given below; the first is written in equivalent residual and geometric detuning forms:

$$D_T \le d^2 \left[ \frac{1}{\Lambda^2} + \frac{T}{2(\Lambda + a)} \right], \text{(22a)}$$

$$D_T \le \frac{\delta_g^2}{B^2} \left[ \frac{1}{\Lambda^2} + \frac{T}{2(\Lambda + a)} \right]. \text{(22b)}$$

$$D_T \le \frac{a^2 d^2 T^4}{48}. \text{(23)}$$

For Eqs. (22a) and (22b), separate the amplitude change and the phase change in Eq. (17), and use $a^2/\Lambda^2 = 1 - d^2/\Lambda^2$, $|\sin^2 u - \sin^2 w| \le |u - w|$, and $\Lambda - a = d^2/(\Lambda + a)$. For Eq. (23), the transverse Bloch pair $(x, y)$ evolves under a planar rotation generated by the residual detuning, with forcing of magnitude at most a. Consequently, $\sqrt{x(s)^2 + y(s)^2} \le as$; integrating the second equation of Eq. (7) gives $|y(s)| \le |d|as^2/2$. Variation of constants in the remaining planar subsystem yields $z(t) - z_0(t) = -d \int_0^t \sin[a(t - s)]y(s)\,ds$. Using the elementary inequality for the sine, the population error satisfies $|p_d(t) - p_0(t)| \le \frac{a^2 d^2}{4} \int_0^t (t - s)\,s^2\,ds = \frac{a^2 d^2 t^4}{48}$. Maximizing over the observation interval proves Eq. (23). Both bounds hold for arbitrary finite observation times.

They are quadratic in $d = \delta_g/B$. For a fixed observation interval with $0 < a_0 T \le \pi$, let $B \to B_0 > 0$, $a \to a_0 > 0$, and $\delta_g \to 0$. Then

$$D_T = C_T \delta_g^2 + o(\delta_g^2), \text{(24)}$$

$$C_T = \frac{1}{B_0^2} \left[ \frac{\sin^2(a_0 T/2)}{a_0^2} - \frac{T \sin(a_0 T)}{4a_0} \right] > 0. \text{(25)}$$

For the coefficient, let $G_a(t) = (1 - \cos at)/(2a^2) - t\sin(at)/(4a)$. A Taylor expansion of Eq. (17) at zero residual detuning gives $p_0(t) - p_d(t) = d^2 G_a(t) + O(d^4)$, uniformly on a fixed finite time interval with a bounded positive speed. Appendix B obtains the same coefficient independently from the general response functional. Since $G_a'(t) = [\sin(at) - at\cos(at)]/(4a)$ is positive for $0 < at \leq \pi$, the limiting coefficient is maximized at the terminal time: $\max_{0 \leq t \leq T} G_{a_0}(t) = G_{a_0}(T)$. Passing to the limit uniformly in the population difference and using the detuning relation in Eq. (15) gives Eqs. (24) and (25).

The coefficient is strictly positive for every nonzero fixed duration inside the geometric interval. At short times it reduces to $a_0^2 T^4 / (48 B_0^2)$, agreeing with the quartic estimate. At fixed $a$ and $B$, the next term is fourth order in $\delta_g$. If the parameter family is differentiable at resonance, the remainder in Eq. (24) is $O\left(\left|\delta_g\right|^3\right)$.

The exact circular saturation is therefore a corollary of Theorem 2, while Eqs. (22a)–(25) provide the model-specific calibration law used in Sec. IV. They do not replace the profile classification in Theorem 3.

# IV. Numerical results and discussion

## A. Numerical results

We express all frequencies in units of a reference $B = 1$ and time in units of $B^{-1}$ for the constant-field example. The unitary integrations in this section employ direct initial-value integration of the two-component Schrödinger equation using an adaptive eighth-order Dormand–Prince method (DOP853), with relative and absolute tolerances $2 \times 10^{-12}$ and $2 \times 10^{-14}$. For the circular and shaped population traces, the instantaneous-basis populations are evaluated on equally spaced time grids with 4001 points; the other grids are specified where used and in the numerical code. The analytic probability is evaluated separately for comparison. All eight figures were regenerated for this version; the additional Lindblad calculation uses the corresponding open-system Bloch equations.

### 1. Circular protocol and quadratic detuning law

Set $\Omega/B = 0.30$, $\Delta/B = \sqrt{0.91}$, so that $\omega_{res}/B = 1.04828484$ and $a_{res}/B = 0.31448545$. Choose $BT = 6$. This time satisfies $aT < \pi$ for all controls in the numerical sweep. Figure 1 compares exact and geometric populations at resonance and at a positive normalized detuning of $0.08$. The direct integration is performed in the laboratory frame of Eq. (13), and the final state is projected onto the instantaneous negative-energy eigenvector.

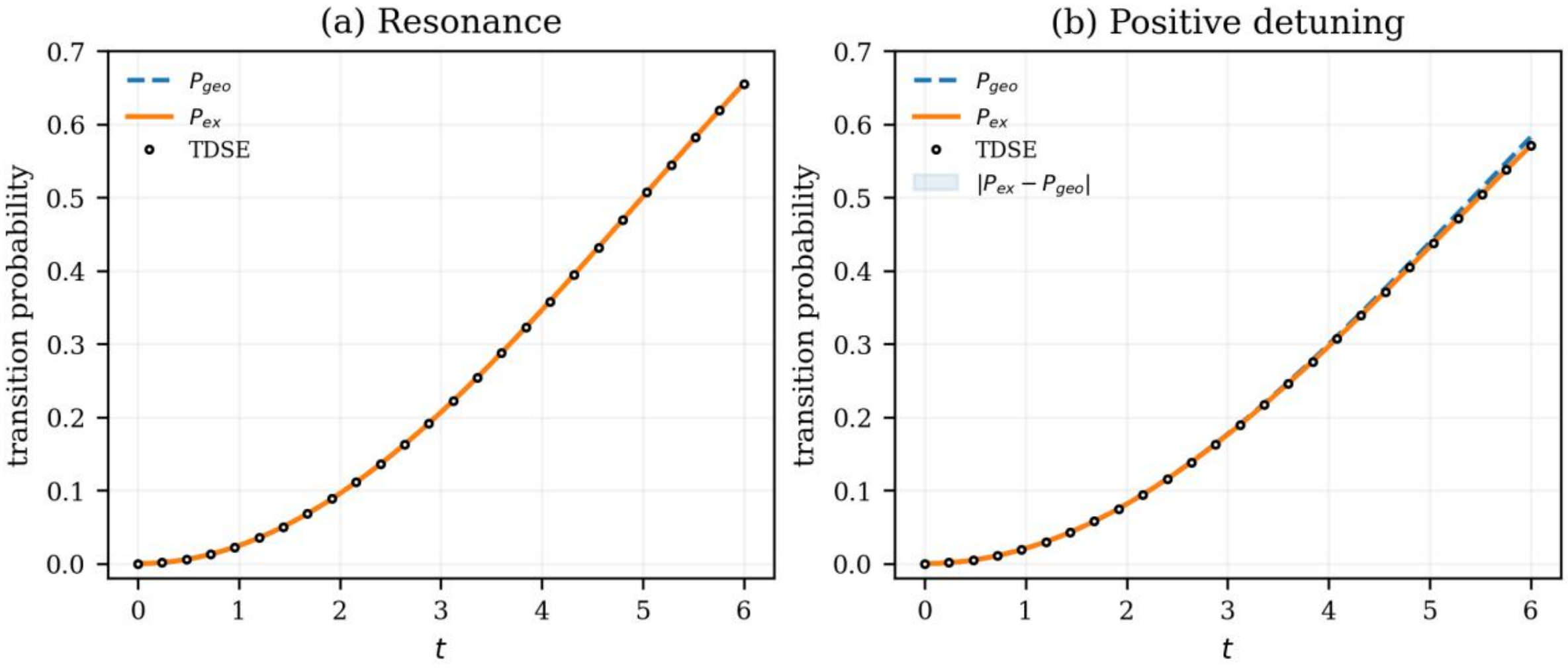

FIG. 1. (a) Resonant circular protocol. (b) Positive geometric detuning. Open symbols are a fresh direct DOP853 integration of the time-dependent Schrödinger equation, the solid line is Eq. (17), and the dashed line is Eq. (8). Parameters are $\Omega/B = 0.30$ and $BT = 6$.

To examine the predicted $\delta_g^2$ law, we vary the signed detuning through $\omega = (B^2 - \delta_g)/\Delta$. We use 27 logarithmically spaced magnitudes in $10^{-3} \leq |\delta_g|/B^2 \leq 0.20$ on each side of resonance. The maximum deviation $D_T$ is obtained on the full 4001-point grid from the direct TDSE solution. Formula (25) gives the dimensionless leading coefficient $B^4 C_T = 2.0938580$ for the selected duration and resonant speed.

Figure 2(a) displays $D_T$ against the squared normalized detuning, with the two signs separated, and shows the finite-time bound (22a) evaluated for each protocol. The curves need not be identical at large detuning because the geometric speed also changes when $\omega$ is varied. Close to resonance they approach the same leading coefficient. Figure 2(b) is a logarithmic plot of the deviation versus the magnitude of the detuning and compares the numerical values to the predicted quadratic line. Fitting the smallest 13 magnitudes separately for each sign yields slopes $1.99385$ (positive) and $2.00593$ (negative). At $|\delta_g|/B^2 = 10^{-3}$, the ratios $D_T/(\delta_g/B^2)^2$ are $2.09071$ and $2.09700$, respectively. They approach the analytic coefficient as the detuning decreases. The largest disagreement between the independently integrated and exactly evaluated probabilities over this sweep is about $1.8 \times 10^{-12}$.

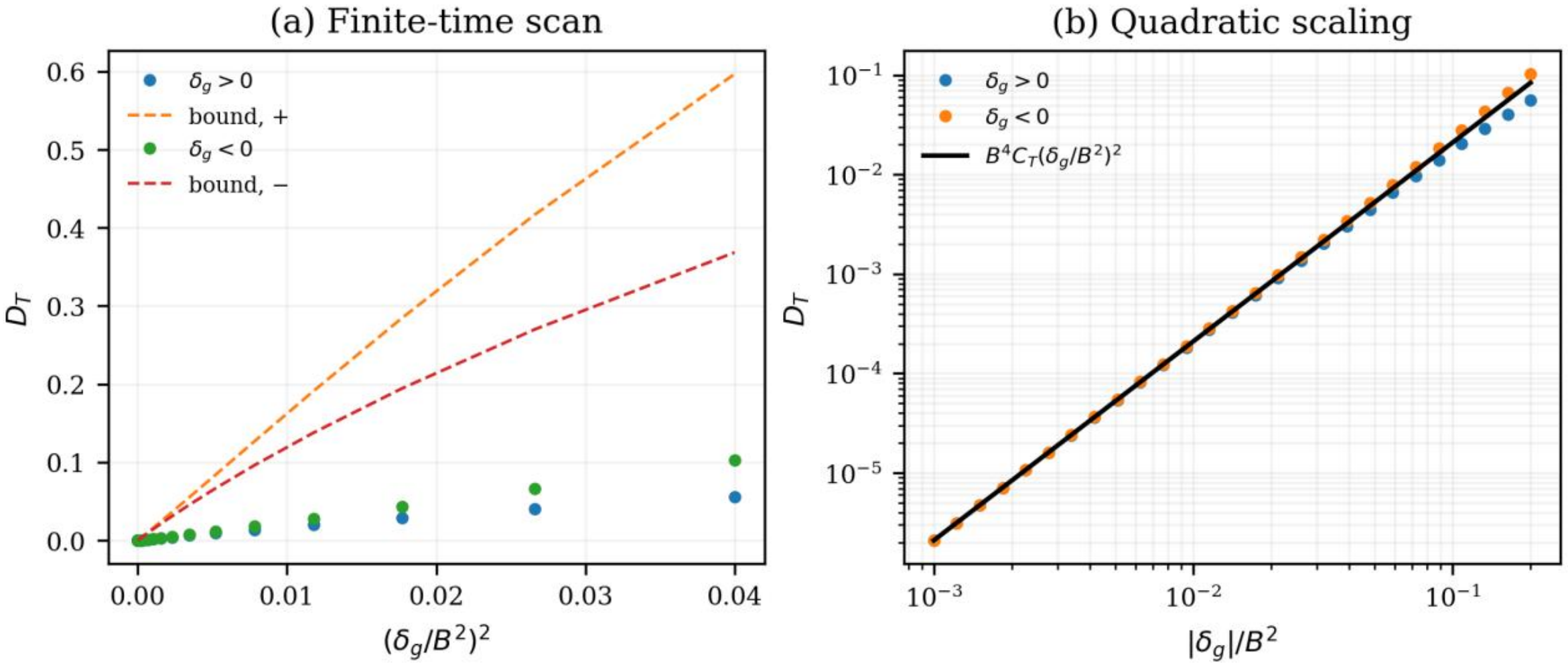

FIG. 2. (a) Fresh direct numerical scan of the maximum deviation against $\left(\delta_g/B^2\right)^2$ on both sides of resonance, including the finite-time upper bounds from Eq. (22a). (b) Log–log scaling and the analytic leading term from Eq. (25). The near-resonance slopes are approximately two. The parameters and time grid are specified in the text.

At the largest sampled detuning, the two branches deviate from the common asymptotic line. This does not violate the theorem, which predicts the leading coefficient in the limit of vanishing detuning and gives a separate nonasymptotic inequality for finite detuning. Keeping the signs distinct is important in a frequency sweep because $a$ is itself a function of $\omega$.

### 2. Nonuniform latitude with time-dependent detuning

For a concrete shaped protocol, choose $\theta = \arctan(0.35)$ and specify

$$\kappa(t) = 1 + 0.25\sin t, \quad \dot{\phi}(t) = \frac{\kappa(t)}{\cos\theta}, \quad (26)$$

$$v(t) = 0.35\kappa(t), \qquad B_\epsilon(t) = \kappa(t) + \epsilon\cos(2t). \quad (27)$$

Time and energies here are expressed in units of an independent reference frequency. All profiles are continuous, and $B_\epsilon(t) > 0$ for $|\epsilon| \leq 0.5$. The path has fixed latitude but a nonuniform azimuthal speed. Its accumulated length is $A(t) = 0.35[t + 0.25(1 - \cos t)]$. With $T = 4$, $A(T) = 1.54469 < \pi$.

The geometry of the path is independent of $\epsilon$. The residual detuning in Eq. (4) is $d(t) = \epsilon\cos(2t)$. We numerically integrate Eq. (4) for the initial positive $\sigma_z$ eigenstate. Figure 3(a) displays populations for $\epsilon = 0,0.25,0.50$; the resonant curve coincides with the exact geometric expression by Theorem 2. The maximum numerical deviation at $\epsilon = 0$ is approximately $8.0 \times 10^{-13}$.

Figure 3(b) displays $D_T$ for 28 logarithmically spaced values from $\epsilon = 0.002$ to $0.50$. The reference bound is Eq. (9), with $\int_0^4 |\cos(2s)| \, ds \simeq 2.50532$. Fitting the smallest 15 amplitudes gives a log–log slope of $1.99999$, and the small-amplitude ratio $D_T/\epsilon^2$ is approximately $0.05182$. The direct integration confirms the quadratic response for noncommuting Hamiltonians at different times.

To test optimality, we set $T = \pi$, $v = 1$, and use the normalized Gaussian residual detuning $d(t) = \lambda h_\rho(t)$ from the optimality construction in Theorem 1. At a fixed integrated amplitude, $D_T/M^2$ is shown in panel (c) as the bump width decreases. The ratio rises from $0.22062$ at $\rho = 0.50$ to $0.24994$ at $\rho = 0.02$. Panel (d) uses $\rho = 0.02$ and $0.002 \leq M \leq 0.05$. The fitted slope is $1.99995$, and the ratio differs by approximately $0.020\%$ of $1/4$ at the smallest amplitude. The width scan uses $M = 0.02$; both sharpness scans use 8001 time samples.

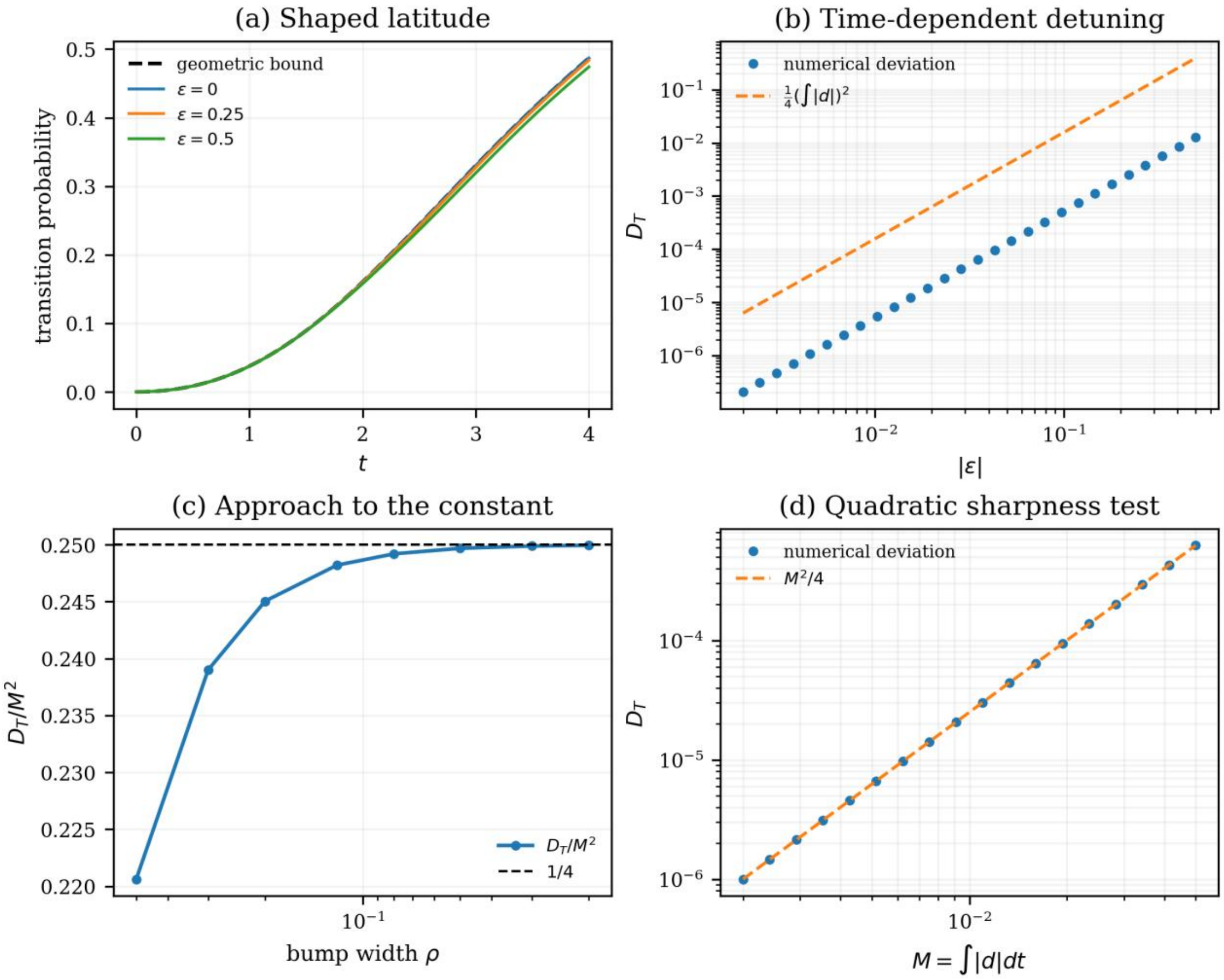

FIG. 3. (a) Shaped latitude with the profiles in Eqs. (26) and (27), showing saturation at zero residual detuning. (b) Quadratic response to a time-dependent residual detuning compared with Eq. (9). (c) Convergence of $D_T/M^2$ to $1/4$ for a detuning bump concentrated near $A = \pi/2$. (d) Quadratic scaling in the amplitude of the concentrating bump. All points were recomputed with DOP853.

For the unitary integrations in Figs. 1–3, the Schrödinger equation is integrated with DOP853 at relative tolerance $2 \times 10^{-12}$ and absolute tolerance $2 \times 10^{-14}$. The circular scan gives a maximum discrepancy of $1.8 \times 10^{-12}$ between direct integration and the exact solution. The sharpness scan is an independent numerical test of the limiting construction in Theorem 1.

## B. Physical interpretation and parameter design

### 1. Resonance versus local adiabaticity

For the circular protocol, the instantaneous coupling between instantaneous eigenstates has magnitude $|\langle -(t)|\partial_t +(t)\rangle| = a/2$. A useful dimensionless local measure of eigenspace motion is $\eta = a/B$. At fixed polar angle with $0 < \theta < \pi/2$, the geometric-resonance condition gives

$$\omega_{\mathrm{res}} = \frac{B}{\cos\theta}, \quad a_{\mathrm{res}} = B\tan\theta, \quad \eta_{\mathrm{res}} = \tan\theta. (28)$$

The duration of complete population transfer at resonance is

$$t_\pi = \frac{\pi}{B\tan\theta}. (29)$$

Even a small instantaneous coupling can produce a large transition over a sufficiently long coherent observation time. The parameter $\eta$ measures local motion, while $\delta_g$ measures proximity to resonance. They characterize different aspects of the evolution. A protocol with $\eta \ll 1$ and $\delta_g = 0$ may therefore reach complete transfer after a long time. This illustrates the limitations of interpreting a local smallness condition as a guarantee of global adiabatic following without considering the drive history.

## 2. Parameter examples

The following dimensionless examples take $B = 1$ and vary the polar angle by choosing the ratio $\Omega/B$.

- **Example A (slow geometric motion):** $\Omega/B = 0.10$, $\Delta/B = 0.994987$, $\omega_{res}/B = 1.005038$, and $\eta_{res} = 0.100504$. The normalized first transfer time is $Bt_\pi = 31.2585$.
- **Example B (intermediate motion):** $\Omega/B = 0.30$, $\Delta/B = 0.953939$, $\omega_{res}/B = 1.048285$, and $\eta_{res} = 0.314485$. The normalized first transfer time is $Bt_\pi = 9.990$.
- **Example C (fast motion):** $\Omega/B = 0.80$, $\Delta/B = 0.600000$, $\omega_{res}/B = 1.666667$, and $\eta_{res} = 1.333333$. The normalized first transfer time is $Bt_\pi = 2.356$.

The three examples have the same magnitude of instantaneous energy splitting but different geometric speeds and operation times. If, for example, an effective qubit is calibrated with $B/(2\pi) = 1\,MHz$, Example B corresponds to $\Omega/(2\pi) = 0.300\,MHz$, $\Delta/(2\pi) \simeq 0.954\,MHz$, $\omega_{res}/(2\pi) \simeq 1.048\,MHz$, and $t_\pi \simeq 1.59\,\mu s$. These are illustrative parameters for the ideal effective Hamiltonian, not specifications of a particular experiment.

## 3. Detuning calibration

For the circular protocol, suppose the oscillation frequency $\Lambda$ and contrast $C_{ex}$ can be obtained from measurements of the instantaneous-basis population. Equations (15)–(17) give

$$a = \Lambda\sqrt{C_{ex}}, \qquad |\delta_g| = B\Lambda\sqrt{1 - C_{ex}}. (30)$$

Provided the splitting $B$ has been independently calibrated, this relation allows the magnitude of the geometric detuning to be determined from populations alone. The sign of the longitudinal effective field is undetermined by the single pair $(\Lambda, C_{ex})$ because its contribution enters quadratically. An independent phase-sensitive measurement, or a controlled scan of the frequency, can resolve that ambiguity.

The local response to small parameter errors follows by differentiating the geometric detuning $\delta_g = B^2 - \Delta\omega$ defined following Eq. (15):

$$\delta(\delta_g) = 2\Omega\,\delta\Omega + (2\Delta - \omega)\,\delta\Delta - \Delta\,\delta\omega. (31)$$

At a resonant operating point, a small parameter vector tangent to the resonance surface makes this linear expression vanish. Along a smooth perturbation family with such a tangent, $\delta_g = O(\epsilon^2)$ and Eq. (22a) gives $D_T = O(\epsilon^4)$ for fixed, finite $T$ when $a$ and $\Lambda$ stay bounded away from zero. This statement concerns the deviation from the geometric expression of the perturbed protocol. This is a distinct fourth-order mechanism from the endpoint null-space cancellation of Theorem 3.

For a target error tolerance $\zeta$ in the circular case, an experimentally useful sufficient condition follows from Eq. (23),

$$|\delta_g| \leq \frac{B\sqrt{48\zeta}}{aT^2}. (32)$$

Equation (22a) gives a complementary condition at longer durations. For shaped protocols the integrated criterion is $\int_0^T |B(s) - \kappa(s)|\, ds \leq 2\sqrt{\zeta}$, by Eq. (9). These criteria require no fitting parameters beyond the calibrated Hamiltonian and prescribed path.

## 4. NV-center effective-qubit application

A concrete implementation uses the effective qubit formed by two dressed electron-spin states of a diamond NV center. In a rotating frame, a phase-programmable microwave field produces the transverse terms proportional to $\Omega$, while the static detuning and microwave phase-ramp rate provide the longitudinal and geometric terms in Eq. (4). The protocol therefore maps directly onto the calibrated two-level Hamiltonian used above, while the NV experiment supplies spin-selective fluorescence readout and standard single-qubit tomography [28].

For a concrete NV implementation, the ground-state spin-one Hamiltonian contains the zero-field splitting $D_{gs}$ and the Zeeman coupling. Representative room-temperature values are $D_{gs}/(2\pi) \simeq 2.87\,GHz$ and $\gamma_{NV}/(2\pi) \simeq 28.024\,GHz/T$ [31]. Selecting one microwave-addressed transition, applying a static bias field to separate the $m_s = +1$ and $m_s = -1$ manifolds, and transforming to the microwave rotating frame produces the effective two-level Hamiltonian (13) after the rotating-wave approximation. The $B$, $\Omega$, and $\Delta$ used below are rotating-frame frequencies. They should therefore be distinguished from the laboratory carrier frequency near the NV transition. The numerical values used in this NV-center mapping are summarized in Table I.

Table I. Parameters used in the NV-center effective-qubit application. The final row refers to the separate shaped protocol of Eqs. (26) and (27).

| Effective quantity | Value used | Experimental interpretation |
| --- | --- | --- |
| $B/(2\pi)$ | $1.000\,MHz$ | Rotating-frame splitting |
| $\Omega/B$ | $0.30$ | Transverse microwave control ratio |
| $\Delta/B$ | $\sqrt{0.91}$ | Calibrated rotating-frame detuning ratio |
| $\omega_{res}/(2\pi)$ | $1.048\,MHz$ | Phase-ramp resonance rate |
| $t_{\pi}$ | $1.59\,\mu s$ | First complete-transfer time |
| $M$ for $\lvert\epsilon\rvert = 0.01$ | $0.0251$ | Integrated residual-detuning budget |

For the intermediate-motion example, take $B/(2\pi) = 1\,MHz$, $\Omega/B = 0.30$, and $\Delta/B = \sqrt{0.91}$. The geometric-resonance frequency and the first complete-transfer time are

$$\omega_{res}/(2\pi) = 1.04828484\,MHz, \qquad t_{\pi} = \frac{\pi}{B\tan\theta} \simeq 1.59\,\mu s. \quad (33)$$

For the shaped-path example in Fig. 3, use the independent frequency scale $B_{\text{ref}} = 2\pi \times 1\,\text{MHz}$ and the residual profile $d(t) = \epsilon B_{\text{ref}}\cos(2B_{\text{ref}}t)$. Implement Eqs. (26) and (27) by programming the microwave phase and, at fixed $\theta = \arctan(0.35)$, calibrating the magnitude of the effective field through $B_{\epsilon}(t) = B_{\text{ref}}[1 + 0.25\sin(B_{\text{ref}}t) + \epsilon\cos(2B_{\text{ref}}t)]$ and $\Omega(t) = B_{\epsilon}(t)\sin\theta, \quad \Delta(t) = B_{\epsilon}(t)\cos\theta$. Thus the rotating-frame gap is time dependent; the frequency used to convert the numerical time axis is the fixed reference scale. Over $B_{\text{ref}}T = 4$, the calibrated integrated error is $M = 2.50532|\epsilon|$. The stability theorem then gives

$$D_T \leq \frac{1}{4}M^2 = 1.56916\epsilon^2. \quad (34)$$

Thus a relative residual amplitude $|\epsilon| = 0.01$ has the deterministic population-deviation bound $D_T \leq 1.57 \times 10^{-4}$ for the ideal coherent model. More generally, imposing $M \leq 0.1$ guarantees $D_T \leq 2.5 \times 10^{-3}$. These inequalities turn a measured phase-ramp or detuning calibration into a finite-time control specification. They concern instantaneous-basis population error. A complete gate-fidelity budget must additionally include phase accumulation, leakage outside the selected NV subspace, readout error, and relaxation and dephasing.

Figure 4 translates this bound into the calibrated NV time scale. Using the reference scale $B/(2\pi) = 1\,MHz$, the horizontal axis in panel (a) is physical time in microseconds. The direct integration for $|\epsilon| = 0.01$ and $0.05$ remains close to the geometric reference, while panel (b) compares the numerically obtained $D_T$ with the analytic envelope $M^2/4$. This figure is a model-based calibration prediction for the effective two-level subspace.

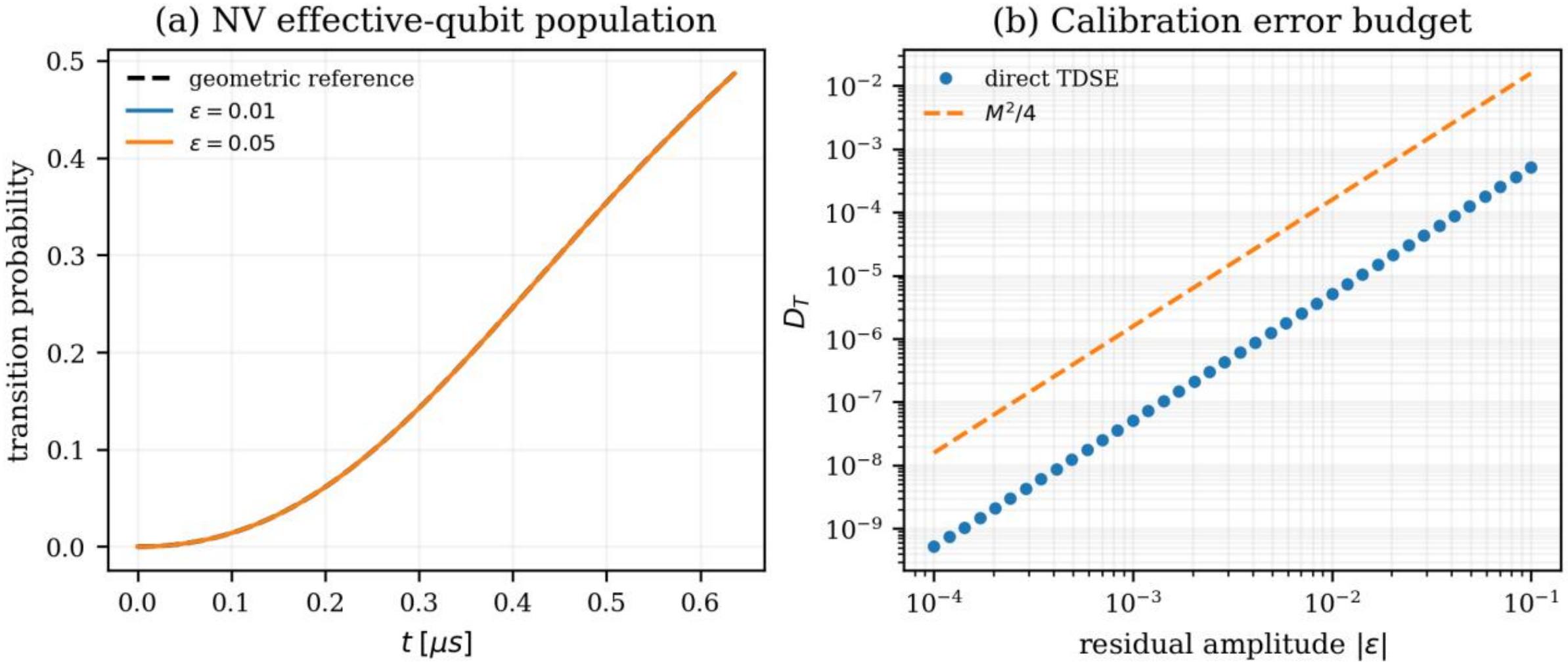

FIG. 4. NV-center calibration example for $B/(2\pi)=1$ MHz and the shaped residual detuning used in Fig. 3. (a) Transition populations in physical time for two residual amplitudes. (b) Maximum population deviation from direct TDSE integration and the stability envelope $M^2/4$.

## 5. Bound-selection benchmark

The two circular estimates serve different duration regimes. For the fixed normalized detuning $\delta_g/B^2 = 0.05$, Fig. 5 compares the deviation evaluated from Eq. (17) on a 20001-point time grid with the long-window estimate (22a) and the quartic short-window estimate (23) as the observation time varies. The quartic bound is substantially tighter at short times, while the first bound becomes more competitive as the accumulated phase grows. This comparison gives a practical rule for selecting the error certificate before an experiment is run.

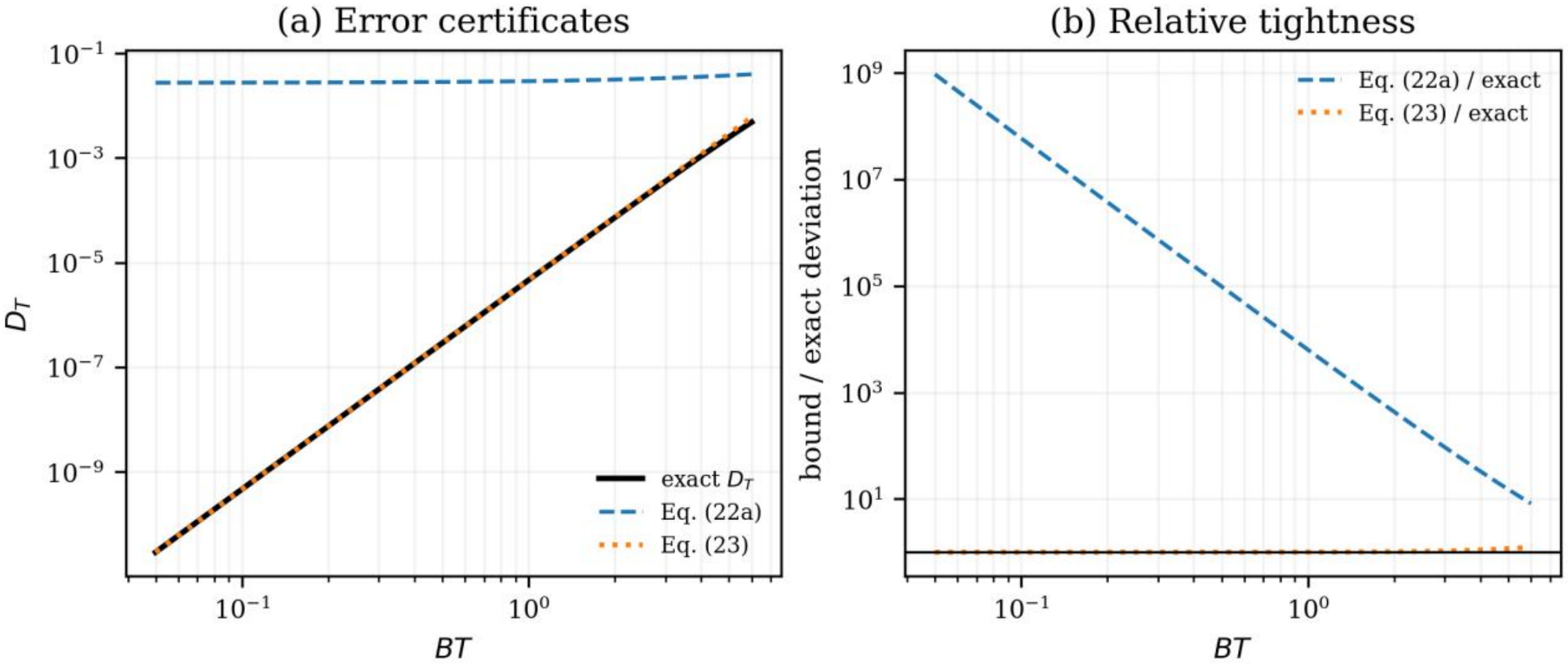

FIG. 5. Bound-selection benchmark for the circular protocol at $\Omega/B = 0.30$, $\Delta/B = \sqrt{0.91}$, and $\delta_g/B^2 = 0.05$. (a) Exact finite-time deviation and the two analytic bounds. (b) Ratios of the bounds to the exact deviation. The quartic estimate is most useful at short durations, while Eq. (22a) is more competitive at longer durations.

## 6. Measurement protocol

A possible test uses a phase-programmable qubit or an effective atomic two-level transition. First calibrate the splitting and the direction of the instantaneous Hamiltonian. Prepare the positive instantaneous energy eigenstate using a coherent basis rotation. Apply the driving protocol, stop the evolution at the chosen measurement time, rotate the instantaneous measurement basis to the readout basis, and measure the negative-energy population. Repeating for several durations reconstructs the transition curve. A sweep of the phase-ramp frequency through $\omega_{res}$ yields the two detuning branches in Fig. 2.

In a spin platform, the Hamiltonian (13) can arise from a magnetic field whose transverse component rotates and whose longitudinal component is constant. Taking the effective gyromagnetic coefficient to have positive sign in the adopted convention, $\Omega = \gamma b_\perp$ and $\Delta = \gamma b_z$. For positive $b_z$ the resonance rate is $\omega_{res} = \gamma(b_\perp^2 + b_z^2)/b_z$. For qubits and atomic transitions, the corresponding rates refer to the calibrated effective Hamiltonian in its chosen rotating frame. Changing the azimuthal phase of the transverse component implements the shaped-path phase profile introduced above.

These tests require the instantaneous-basis populations. They also connect with shortcut-to-adiabaticity protocols and experimentally feasible effective two-level controls [17,18,19]. The same measurement logic applies to silicon spin qubits and tunable superconducting circuits, where off-resonance errors and gate-time reduction are central design constraints [25,27]. They can be supplemented by tomography in the moving basis, which directly accesses the component $y(t)$ in Eq. (7). The identity $\dot{y} = dx$ explains the absence of a first-order population deficit while a first-order transverse Bloch component can still develop. Such phase-sensitive information is useful when the sign or timing of a residual geometric detuning is of interest.

## 7. Quasistatic fluctuations

Let the parameters vary randomly between repetitions of a protocol, remaining fixed within each run of the circular driving experiment. Suppose $B$ and $\Lambda$ are bounded away from zero and $a > 0$ on the fluctuation ensemble. Equation (22b) holds pointwise for each realization, so expectation gives

$$\mathbb{E}[D_T] \leq \mathbb{E}[\frac{\delta_g^2}{B^2}\left(\frac{1}{\Lambda^2} + \frac{T}{2(\Lambda+a)}\right)]. (35)$$

No assumption of Gaussian fluctuations is required. If the factors multiplying $\delta_g^2$ are uniformly bounded by a constant, the average error is bounded by that constant times $\mathbb{E}[\delta_g^2]$, which equals the variance plus the squared mean. Thus fluctuations around a mean-resonant operating point generate a second-moment contribution. Tangential calibration errors remain favorable because they can reduce the leading detuning itself.

For fluctuating time profiles on a fixed regular trajectory, the same pointwise reasoning applied to Eq. (9) gives $\mathbb{E}[D_T] \leq \frac{1}{4}\mathbb{E}[\left(\int_0^T |d(s)|\, ds\right)^2]$ whenever the expectation exists. The statements refer to classical control fluctuations acting through a coherent Hamiltonian. Irreversible relaxation and dephasing would require a dynamical model for the environment.

## 8. Amplitude- and slew-limited residual detuning

The integrated criterion also gives directly usable bounds for controls with finite amplitude or finite slew rate. If $|d(t)| \leq d_{\max}$ on $[0, T]$, then

$$D_T \leq \frac{1}{4} d_{\max}^2 T^2. (36)$$

If in addition $d(0) = 0$ and $|\dot{d}(t)| \leq L_d$, then $|d(t)| \leq L_d t$ and

$$D_T \leq \frac{1}{16} L_d^2 T^4. (37)$$

The smaller of these two bounds can be used when both specifications are available. These corollaries retain the nonperturbative character of Theorem 1 while translating it into amplitude and slew-rate requirements that can be checked on a calibrated waveform. They also clarify the physical meaning of the sharp $1/4$ constant. The constant is optimal over the unrestricted continuous class, while finite-bandwidth or finite-slew hardware selects a narrower admissible class for which the additional hardware bounds can be tighter.

## C. Additional numerical validation

Figure 6 tests the function-space statement in Theorem 3. For $\eta(r) = 1$, the response $Q_\eta(R)$ is strictly positive up to and at the antipodal endpoint. For the null-space profile $\eta(r) = \cos r$, $\int_0^\pi \eta(r) \sin r \, dr = 0$, so the endpoint second-order response vanishes while $Q_\eta(R) > 0$ for every $0 < R < \pi$. Direct integration at $R = \pi$ gives an $O(\epsilon^4)$ population deficit, as predicted by the analytic expansion. This numerical test separates transient phase-sensitive response from endpoint population cancellation.

For this null profile, $J(r) = \sin^2 r/2$ and Eq. (21b) reduces to $Q_{\cos}(R) = \sin R(2R - \sin 2R)/64$. In the path-length equations, the second-order transverse component at the endpoint is $x_2(\pi) = -\int_0^\pi \cos^2 r \sin^2 r \, dr/2 = -\pi/16$. The unit-length Bloch identity, evenness of the population, and the vanishing first-order endpoint transverse component then give $p_0(\pi) - p_{\epsilon h}(\pi) = \pi^2 \epsilon^4/1024 + O(\epsilon^6)$. The endpoint deficit is evaluated numerically as the squared surviving positive-state amplitude, avoiding loss of precision from subtracting populations close to one. The fit across the sampled amplitudes gives slope 3.99996, consistent with fourth-order scaling. Panel (c) uses $\epsilon = 0.05$.

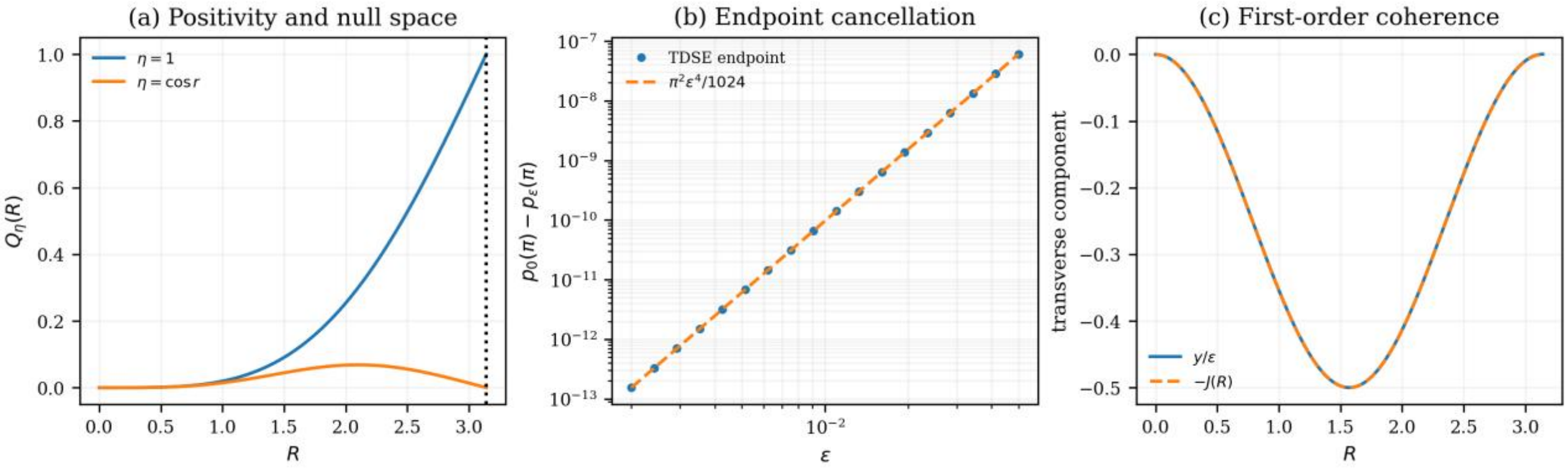

FIG. 6. Numerical test of Theorem 3. (a) The analytic response functional for a strictly positive profile and an endpoint-null profile. (b) Endpoint population deficit for $\eta(r) = \cos r$, compared with the analytic fourth-order coefficient after the second-order term cancels. (c) Scaled transverse Bloch component compared with $-J(R)$.

### 1. Non-latitude regular path

To test a genuinely non-latitude trajectory, choose

$$\theta(t) = 0.60 + 0.08\sin(0.70t), \qquad \phi(t) = 1.00t + 0.20\sin(0.70t), \qquad 0 \leq t \leq 4. \quad (38)$$

The speed and signed curvature are evaluated from Eqs. (2) and (3). For this path, $v(t) > 0$, $\kappa(t) > 0$, and $A(4) = 2.4807 < \pi$. Setting $B(t) = \kappa(t)$ gives exact saturation by Theorem 2. Adding the residual profile $d(t) = \epsilon\cos(1.3t)$ tests Theorem 1 without a constant-latitude reduction. For $\epsilon = 0.08$, we integrate the original laboratory-frame Hamiltonian (1) and the moving-frame equation (4) independently, evaluating the path derivatives analytically. The maximum difference of the corresponding populations across resonant and detuned runs is below $1.7 \times 10^{-12}$. The residual-run population deviation is about $1.6023 \times 10^{-3}$, below the Eq. (9) bound of $9.1956 \times 10^{-3}$.

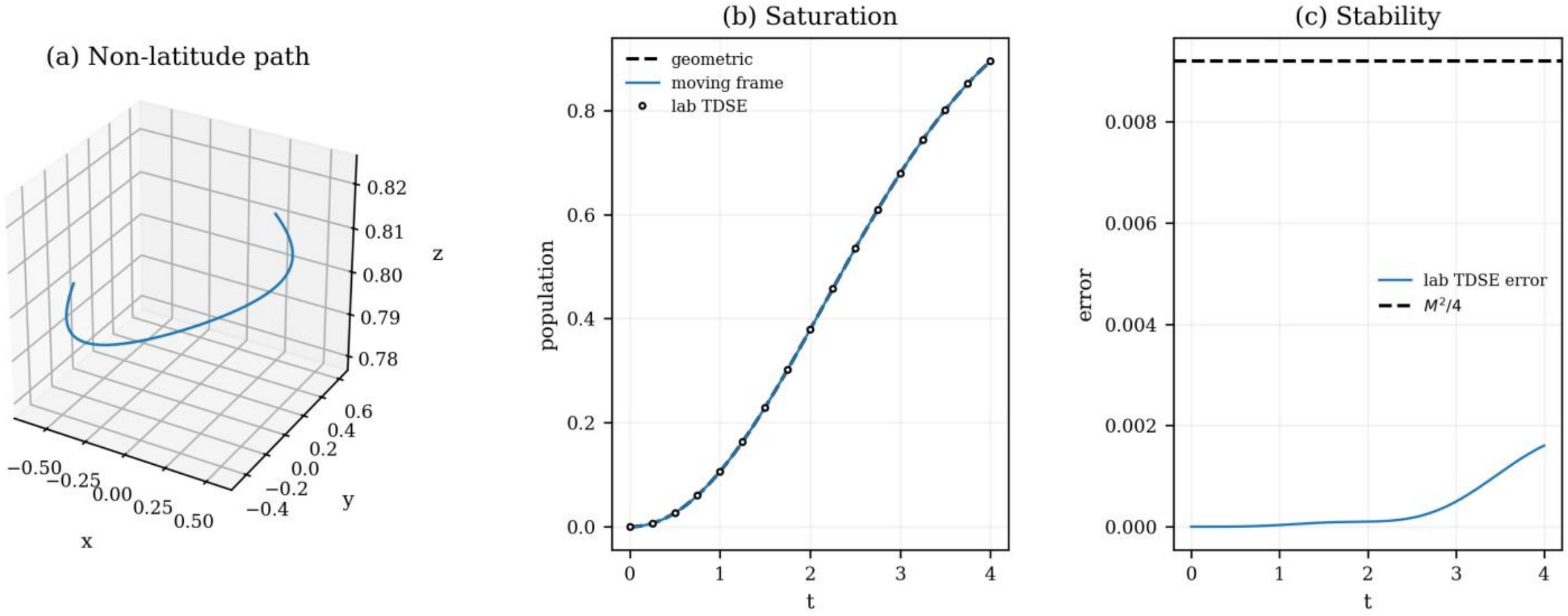

FIG. 7. Non-latitude regular-path test. (a) The path on the Bloch sphere. (b) Exact saturation at $B = \kappa$ compared with the geometric population using moving-frame and laboratory-frame solutions. (c) Residual-detuning error compared with the uniform bound.

### 2. Finite-decoherence scope test

The theorems concern unitary two-level dynamics. To quantify the scope of that assumption, we also integrate a Lindblad model in the moving frame with a pure-dephasing rate $\gamma_\phi$. The dephasing term is $\gamma_\phi(\sigma_z \rho \sigma_z - \rho)/2$. The unitary curve is recovered, up to numerical integration error, at $\gamma_\phi = 0$, while finite $\gamma_\phi$ produces an additional population deviation that is not included in $M(T)^2/4$. This comparison does not extend the theorem to open systems. It gives an experimental error-budget separation between coherent geometric mismatch and irreversible dephasing.

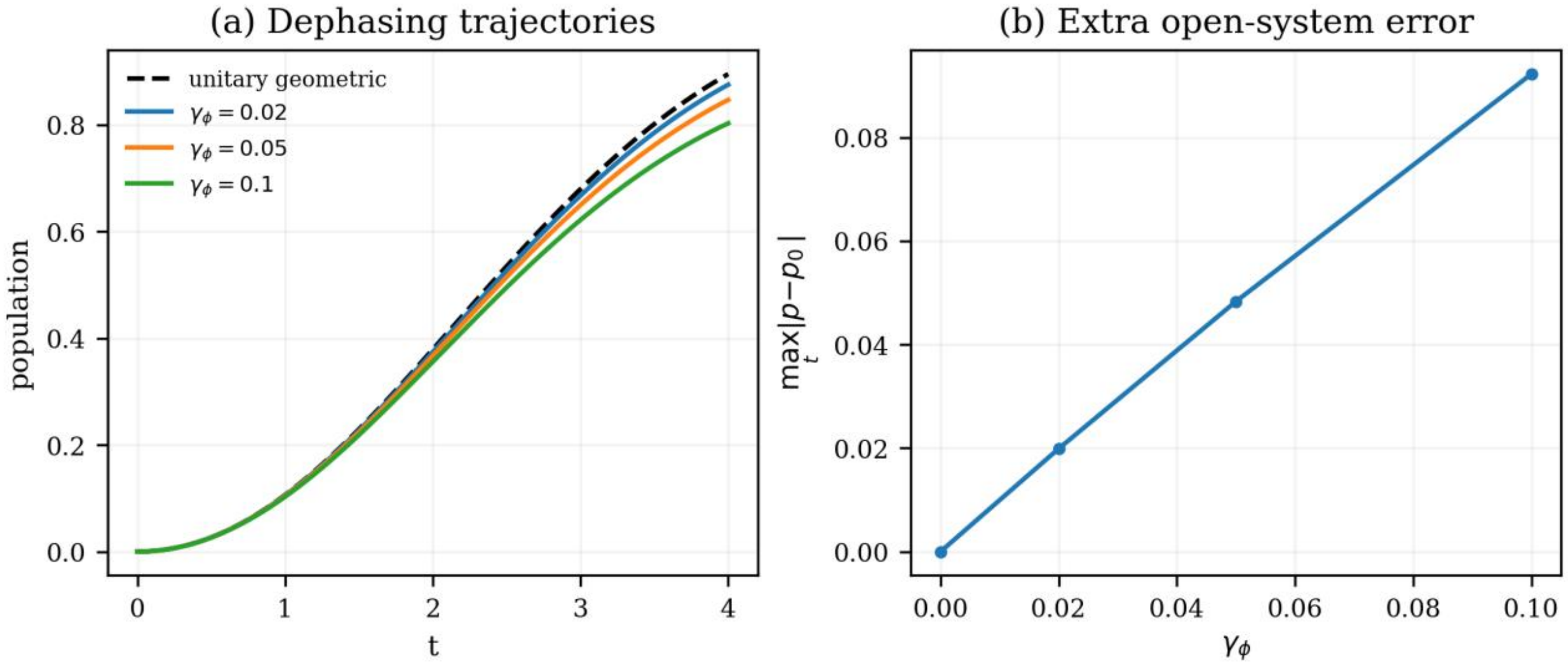

FIG. 8. Lindblad scope test for the non-latitude protocol. The unitary geometric reference is compared with finite-dephasing trajectories, and the additional deviation is plotted against $\gamma_\phi$.

## D. Discussion and limitations

The results reveal three levels of geometric-resonance analysis. The first is the universal upper bound, which follows from the motion of a commuting projector and therefore requires no exact solution. The second is the saturation criterion. In our solvable example it is an algebraic condition equivalent to orthogonality between the co-rotating effective field and the instantaneous eigenaxis. In the regular-path formulation it becomes the identity $B = \kappa$. The third is a quantitative description of stability, with nonasymptotic bounds and asymptotic coefficients for both constant and time-dependent detuning.

It is important to specify the quantity being controlled. The difference between an exact population and the geometric bound for the actual path is even under reversal of the residual detuning in the moving frame. Hence its linear response vanishes. This symmetry does not preclude first-order changes in the complex transition amplitude, and does not guarantee that errors relative to a separately specified target gate are quadratic. For a protocol used for a quantum gate, the phases and the action on arbitrary initial states must also be examined.

The regular-path formulation assumes nonzero speed throughout the interval so that the tangent frame is defined. At isolated stationary points, one can treat adjacent regular segments if their limiting frames and propagators are compatible. A general treatment of paths with corners or intervals of vanishing speed needs separate matching conditions. The energy splitting must remain positive for the instantaneous eigenspaces to be well defined throughout the protocol. Furthermore, the bound as a probability envelope is restricted to cumulative path length at most $\pi$, though the time-dependent stability estimate continues to compare two actual populations at arbitrary finite times.

The NV example illustrates the role of the bound in an experimental calibration loop. The measured contrast determines the magnitude of the circular geometric detuning through Eq. (30), while a phase-sensitive scan determines its sign. For a shaped protocol, the time-resolved detuning record supplies $M$ directly. This separates a universal population guarantee from platform-specific noise and decoherence models. The same distinction is relevant to recent geometric-control demonstrations in diamond and to geometric optimization proposals for neutral-atom devices [28,30].

The distinction between the geometric speed and geodesic rotation rate is essential. The speed-based envelope belongs to the quantum-speed-limit and geometric-tensor family [6,7], while the signed curvature correction belongs to the quantum-geometric-potential and geometric-amplitude-factor family [3,20]. Speed governs the path-length bound, while signed geodesic rotation rate enters the longitudinal part of the Hamiltonian in the moving frame. Along a great-circle path the latter vanishes. Exact saturation for a regular great-circle path with a strictly positive gap is therefore excluded by Theorem 2, even though such a path has a nonzero speed. Circular paths with positive geodesic rotation rate allow the longitudinal component to cancel dynamically.

## V. Conclusion

We have derived a finite-time projector bound for nonadiabatic transitions and characterized its saturation by a class of driven two-level Hamiltonians. For the circular protocol, the exact solution yields a perfect-square identity between the precession frequency and the geometric speed. The identity defines the geometric-resonance condition and leads to a strict saturation criterion, complementary nonasymptotic bounds, and an exact leading coefficient of the quadratic finite-time detuning law.

For regular nonuniform Bloch-sphere trajectories, the moving-frame formulation shows that saturation occurs precisely when the instantaneous energy splitting equals the local signed geodesic rotation rate. The symmetry of the effective Hamiltonian gives a quadratic stability theorem with the sharp uniform constant $1/4$ for arbitrary continuous residual detuning, together with a second-order response functional. Numerical solutions of the Schrödinger equation confirm the predicted scaling for both circular and shaped protocols. The resulting analytic estimates provide specific criteria for finite-time control, population transfer, calibration of coherent two-level systems, and amplitude- or slew-limited waveform design. The bound-selection benchmark shows how the analytic certificates should be chosen as the observation duration changes. The response-structure test in Fig. 6, the non-latitude test in Fig. 7, the Lindblad scope test in Fig. 8, the NV-center case study in Fig. 4, and the bound-selection benchmark in Fig. 5 show how the integrated-detuning variable and the endpoint null space can be converted into experimentally measurable population-error budgets and coherence signatures, while the same effective-Hamiltonian design rules can be transferred to silicon spin, superconducting, and neutral-atom platforms.

## Data Availability Statement

All numerical data underlying Figs. 1–8, together with the parameter files used to generate the plots, are included in the accompanying reproducibility package. The package is prepared for public deposition in a versioned repository such as Zenodo. During peer review, the complete package can be provided to the editors and referees by the corresponding author.

## Code Availability Statement

The Python scripts used to integrate the Schrödinger equation, evaluate the analytic expressions, generate Figs. 1–8, and export the CSV data are included in the accompanying reproducibility package. The scripts use NumPy, SciPy, and Matplotlib. A pinned requirements file, a Conda environment specification, numerical parameters and computed diagnostics, and a regression-check script are included.

## AI Use Disclosure

OpenAI Codex was used for assistance with literature organization, manuscript drafting and revision, symbolic consistency checks, numerical-code preparation, and figure generation. The author directed these uses, independently checked all derivations, theorems, formulas, numerical results, figures, and references, and takes full responsibility for the submitted manuscript.

## Author Verification Statement

All theorems, formulas, numerical values, and numerical figures reported in this manuscript were independently verified by the author.

## Appendix A. Exact transition probability

For completeness, in the co-rotating frame denote the initial field direction and effective precession vector by

$$\mathbf{n}_0 = (\Omega, 0, \Delta)/B, \qquad \mathbf{k} = (\Omega, 0, \Delta - \omega). \text{ (A1)}$$

Since $K = \mathbf{k} \cdot \boldsymbol{\sigma}/2$, its square is $\Lambda^2 I/4$. For the state initially polarized along $\mathbf{n}_0$, the term of the propagator proportional to the identity contributes zero to the transition amplitude between opposite eigenstates. Therefore

$$P_{ex}(t) = \frac{|\langle -|\mathbf{k}\cdot\boldsymbol{\sigma}|+\rangle|^2}{\Lambda^2} \sin^2(\Lambda t/2). \text{ (A2)}$$

The squared matrix element in the numerator is the squared component of $\mathbf{k}$ perpendicular to $\mathbf{n}_0$, namely $\|\mathbf{k}\|^2 - (\mathbf{k} \cdot \mathbf{n}_0)^2 = \|\mathbf{k} \times \mathbf{n}_0\|^2$. Explicitly,

$$\mathbf{k} \cdot \mathbf{n}_0 = \frac{B^2 - \Delta\omega}{B}, \qquad \|\mathbf{k} \times \mathbf{n}_0\| = \frac{\omega\Omega}{B}. \text{ (A3)}$$

It follows that $\Lambda^2 = a^2 + d^2$ and the transition probability is Eq. (17).

## Appendix B. Constant-detuning response functional

In Theorem 3, set $v(t) = a$ and $h(t) = 1$. Then $A(t) = at$ and $J(as) = (1 - \cos as)/a$. Writing $Q_1(t) \equiv Q_{\eta=1/a}(at)$, Eq. (21a) becomes

$$Q_1(t) = \frac{1}{2a} \int_0^t (1 - \cos as) \sin[a(t - s)] \, ds. \text{ (B1)}$$

The first integral is $(1 - \cos at)/a$. For the second, write $\sin[a(t - s)]\cos(as) = [\sin(at) + \sin(at - 2as)]/2$. Its integral is $t \sin at/2$ because the last term integrates to zero. Thus

$$Q_1(t) = \frac{1 - \cos at}{2a^2} - \frac{t \sin at}{4a}. \text{ (B2)}$$

This confirms that the general response reduces to the circular Taylor coefficient $-\partial p_d(t)/\partial(d^2)|_{d=0}$, as used in Eqs. (24) and (25).

## Appendix C. Dimensionless formulation for numerical reproduction

For constant $B$, define $\tau = Bt$, $r = \Omega/B$, $z = \Delta/B$, $\nu = \omega/B$, and $\varepsilon_g = \delta_g/B^2$. Since $r^2 + z^2 = 1$, the relevant dimensionless frequencies are

$$\alpha = a/B = \nu r, \quad \lambda = \Lambda/B = \sqrt{r^2 + (z - \nu)^2}, \quad \varepsilon_g = 1 - z\nu. \text{(C1)}$$

The identity is $\lambda^2 = \alpha^2 + \varepsilon_g^2$. The finite-time comparison can be computed without any further dimensional parameters,

$$P_{ex}(\tau) = \frac{\alpha^2}{\lambda^2} \sin^2(\lambda\tau/2), \quad P_{geo}(\tau) = \sin^2(\alpha\tau/2). \text{(C2)}$$

The dimensionless version of Eq. (22a) is

$$D_T \leq \varepsilon_g^2 [\frac{1}{\lambda^2} + \frac{BT}{2(\lambda+\alpha)}]. \text{(C3)}$$

The numerical sweep in Sec. IV A 1 uses $r = 0.30$, $z = \sqrt{1 - r^2}$, and $\nu = (1 - \varepsilon_g)/z$. Initial positive and negative eigenvectors at zero phase can be chosen as $\left(\cos(\theta/2), \sin(\theta/2)\right)^{\mathsf{T}}$ and $\left(-\sin(\theta/2), \cos(\theta/2)\right)^{\mathsf{T}}$. At time $\tau$, the latter vector is multiplied by $\exp(-i\nu\tau\sigma_z/2)$ before projection. The numerical curve is obtained directly from the original Hamiltonian with this final measurement basis.

## References

[1] T. Kato, “On the adiabatic theorem of quantum mechanics,” J. Phys. Soc. Jpn. **5**, 435 (1950).

[2] M. V. Berry, “Quantal phase factors accompanying adiabatic changes,” Proc. R. Soc. A **392**, 45 (1984), DOI: 10.1098/rspa.1984.0023.

[3] J.-D. Wu, M.-S. Zhao, J.-L. Chen, and Y.-D. Zhang, “Adiabatic condition and quantum geometric potential,” Phys. Rev. A **77**, 062114 (2008), DOI: 10.1103/PhysRevA.77.062114.

[4] J. M. S. Lehto and K.-A. Suominen, “Geometry of adiabatic Hamiltonians for two-level quantum systems,” J. Phys. A: Math. Theor. **48**, 235301 (2015), DOI: 10.1088/1751-8113/48/23/235301.

[5] T. Suzuki, H. Nakazato, R. Grimaudo, and A. Messina, “Analytic estimation of transition between instantaneous eigenstates of quantum two-level system,” Sci. Rep. **8**, 17433 (2018), DOI: 10.1038/s41598-018-35741-5.

[6] T. Hatomura and G. Kato, “Bounds for nonadiabatic transitions,” Phys. Rev. A **102**, 012216 (2020), DOI: 10.1103/PhysRevA.102.012216.

[7] N. Il’in and O. Lychkovskiy, “Quantum speed limits for adiabatic evolution, Loschmidt echo and beyond,” Int. J. Theor. Phys. **60**, 640–649 (2021), DOI: 10.1007/s10773-020-04458-5.

[8] S. Jansen, M.-B. Ruskai, and R. Seiler, “Bounds for the adiabatic approximation with applications to quantum computation,” J. Math. Phys. **48**, 102111 (2007), DOI: 10.1063/1.2798382.

[9] M. V. Berry, “Transitionless quantum driving,” J. Phys. A: Math. Theor. **42**, 365303 (2009), DOI: 10.1088/1751-8113/42/36/365303.

[10] M. Demirplak and S. A. Rice, “Adiabatic population transfer with control fields,” J. Phys. Chem. A **107**, 9937–9945 (2003), DOI: 10.1021/jp030708a.

[11] M. Kolodrubetz, D. Sels, P. Mehta, and A. Polkovnikov, “Geometry and non-adiabatic response in quantum and classical systems,” Phys. Rep. **697**, 1–87 (2017), DOI: 10.1016/j.physrep.2017.07.001.

[12] J. P. Provost and G. Vallée, “Riemannian structure on manifolds of quantum states,” Commun. Math. Phys. **76**, 289–301 (1980), DOI: 10.1007/BF02193559.

[13] T. Hatomura, “Shortcuts to adiabaticity: theoretical framework, relations between different methods, and versatile approximations,” J. Phys. B: At. Mol. Opt. Phys. **57**, 102001 (2024), DOI: 10.1088/1361-6455/ad38f1.

[14] S. Deffner and S. Campbell, “Quantum speed limits: from Heisenberg’s uncertainty principle to optimal quantum control,” J. Phys. A: Math. Theor. **50**, 453001 (2017), DOI: 10.1088/1751-8121/aa86c6.

[15] K. Takahashi, “Quantum lower and upper speed limits using reference evolutions,” New J. Phys. **24**, 065004 (2022), DOI: 10.1088/1367-2630/ac7607.

[16] I. I. Rabi, “Space quantization in a gyrating magnetic field,” Phys. Rev. **51**, 652 (1937), DOI: 10.1103/PhysRev.51.652.

[17] D. Guéry-Odelin, A. Ruschhaupt, A. Kiely, E. Torrontegui, S. Martínez-Garaot, and J. G. Muga, “Shortcuts to adiabaticity: concepts, methods, and applications,” Rev. Mod. Phys. **91**, 045001 (2019), DOI: 10.1103/RevModPhys.91.045001.

[18] A. del Campo, “Shortcuts to adiabaticity by counterdiabatic driving,” Phys. Rev. Lett. **111**, 100502 (2013), DOI: 10.1103/PhysRevLett.111.100502.

[19] Y.-C. Li and X. Chen, “Shortcut to adiabatic population transfer in quantum three-level systems: effective two-level problems and feasible counterdiabatic driving,” Phys. Rev. A **94**, 063411 (2016), DOI: 10.1103/PhysRevA.94.063411.

[20] M. V. Berry, “Geometric amplitude factors in adiabatic quantum transitions,” Proc. R. Soc. A **430**, 405–411 (1990), DOI: 10.1098/rspa.1990.0096.

[21] S. Takayoshi, J. Wu, and T. Oka, “Nonadiabatic nonlinear optics and quantum geometry—Application to the twisted Schwinger effect,” SciPost Phys. **11**, 075 (2021), DOI: 10.21468/SciPostPhys.11.4.075.

[22] K. Sasaki, Y. Nakamura, T. Teraji, T. Oka, and K. Kobayashi, “Demonstration of geometric diabatic control of quantum states,” Phys. Rev. A **107**, 053113 (2023), DOI: 10.1103/PhysRevA.107.053113.

[23] D. Daems, A. Ruschhaupt, D. Sugny, and S. Guérin, “Robust quantum control by a single-shot shaped pulse,” Phys. Rev. Lett. **111**, 050404 (2013), DOI: 10.1103/PhysRevLett.111.050404.

[24] T. J. Green, J. Sastrawan, H. Uys, and M. J. Biercuk, “Arbitrary quantum control of qubits in the presence of universal noise,” New J. Phys. **15**, 095004 (2013), DOI: 10.1088/1367-2630/15/9/095004.

[25] L.-J. Guo, H. Xu, Z.-Y. Fang, T. Chen, K. Wei, and C. Zhang, “Optimizing nonadiabatic geometric quantum gates against off-resonance error in a silicon-based spin qubit,” Phys. Rev. A **107**, 012604 (2023), DOI: 10.1103/PhysRevA.107.012604.

[26] M. T. Ahari and Y. Tserkovnyak, “Proposal for a nonadiabatic geometric gate with an Andreev spin qubit,” Phys. Rev. A **109**, 032601 (2024), DOI: 10.1103/PhysRevA.109.032601.

[27] M.-R. Yun, Z. Shan, L.-L. Sun, L.-L. Yan, Y. Jia, S.-L. Su, and G. Chen, “One-step implementation of a nonadiabatic geometric fSim gate in superconducting circuits,” Phys. Rev. A **110**, 022608 (2024), DOI: 10.1103/PhysRevA.110.022608.

[28] S.-Q. Chen, Q.-T. Duan, C. Zhang, and H. Lu, “Multiple-noise-resilient nonadiabatic geometric quantum control of solid-state spins in diamond,” Phys. Rev. A **112**, 062615 (2025), DOI: 10.1103/PhysRevA.112.062615.

[29] S. Hu, S. Li, M. Hu, and Z. Lei, “Symmetry-protected Landau-Zener-Stückelberg-Majorana interference and nonadiabatic topological transport of edge states,” Phys. Rev. A **111**, 052414 (2025), DOI: 10.1103/PhysRevA.111.052414.

[30] Y. Liang, T. Zhou, P.-Y. Song, J.-L. Wu, and Z.-Y. Xue, “Error-resilient quantum computation in Rydberg atoms by geometric optimization,” Phys. Rev. Applied **25**, 064003 (2026), DOI: 10.1103/6x8r-5gj1.

[31] F. M. Stürner, A. Brenneis, T. Buck, J. Kassel, R. Rölver, T. Fuchs, A. Savitsky, D. Suter, J. Grimmel, S. Hengesbach, M. Förtsch, K. Nakamura, H. Sumiya, S. Onoda, J. Isoya, and F. Jelezko, “Integrated and Portable Magnetometer Based on Nitrogen-Vacancy Ensembles in Diamond,” Adv. Quantum Technol. **4**, 2000111 (2021), DOI: 10.1002/qute.202000111.

[32] D. Stefanatos, N. Iliopoulos, V. Karanikolas, and E. Paspalakis, “Shortcuts to adiabaticity for a qubit using detuning control,” J. Phys.: Conf. Ser. **1391**, 012019 (2019), DOI: 10.1088/1742-6596/1391/1/012019.

[33] C. Xu, J. Wu, and C. Wu, “A quantized inter-level character in quantum systems,” arXiv:1712.00082 (2017).